\documentclass[aps,pra,tightenlines,10pt,notitlepage,nofootinbib,twocolumn,superscriptaddress]{revtex4-2}
\usepackage{amsmath,epsfig,amssymb}
\usepackage{bbm}
\usepackage{bm}

\usepackage{afterpage}

\usepackage{times}
\usepackage{amsthm}
\usepackage{amsmath}
\usepackage{amsfonts}
\usepackage{comment}
\usepackage{color}
\usepackage[caption=false]{subfig}
\usepackage{multirow}
\usepackage[normalem]{ulem}
\usepackage{qcircuit}
\usepackage{braket}
\usepackage{amsfonts,amssymb,dsfont}
\usepackage{graphicx}

\usepackage{inputenc}
\usepackage{dsfont}
\usepackage{array}
\usepackage{tabularx}
\usepackage[ruled,vlined]{algorithm2e}

\usepackage[acronym,shortcuts]{glossaries}
\usepackage{hyperref}
\hypersetup{
    colorlinks=true,     
    linkcolor=red,          
  citecolor=magenta,        
    filecolor=magenta,      
    urlcolor=cyan,           
    runcolor=cyan
}

\begin{document}
\title{Connecting  Nonstabilizerness to Problem Hardness in the Quantum Approximate Optimization Algorithm
}

\author{Georgios Arapantonis}
\affiliation{William H. Miller III Department of
Physics and Astronomy, Johns Hopkins University, Baltimore, Maryland 21218, USA}

\author{Ben Shalom Elhadad}
\altaffiliation{Current Affiliation: Technion – Department of Physics, Technion – Israel Institute of Technology, Haifa, Israel}
\affiliation{William H. Miller III Department of
Physics and Astronomy, Johns Hopkins University, Baltimore, Maryland 21218, USA}

\author{Gregory Quiroz}
\affiliation{William H. Miller III Department of
Physics and Astronomy, Johns Hopkins University, Baltimore, Maryland 21218, USA}
\affiliation{Johns Hopkins University Applied Physics Laboratory, Laurel, Maryland 20723, USA}

\author{Paraj Titum}
\affiliation{William H. Miller III Department of
Physics and Astronomy, Johns Hopkins University, Baltimore, Maryland 21218, USA}
\affiliation{Johns Hopkins University Applied Physics Laboratory, Laurel, Maryland 20723, USA}

\begin{abstract} 
    The quantum approximate optimization algorithm (QAOA) is a leading approach to solving optimization problems on near-term devices. However, its applicability to large-scale problems depends on the scaling of quantum resource requirements. Here, we explore the relationship between classical problem hardness and nonstabilizerness —also known as magic— within QAOA. Using numerical simulations of the Maximum Satisfiability problem as a test case, we leverage clause density (the ratio of clauses to variables) to systematically tune problem hardness. Our results reveal that the dynamics and scaling of magic in QAOA depend strongly on clause density, demonstrating a clear link between magic growth and problem characteristics. We also investigate the statistics of the Pauli spectrum, which we define as the set of expectation values of all Pauli operators. Our analysis shows that the distribution expands and contracts depending on the problem’s clause density, which we characterize with a phenomenological variational model. Together, these findings establish a direct connection between classical hardness and the quantum resources required by QAOA. 
\end{abstract}
\maketitle

\section{Introduction}
\label{Section:Introduction}

Variational quantum algorithms (VQAs) are considered a prominent approach for near-term quantum computing \cite{Cerezo_VQA_Review_2021}. In these algorithms, a parameterized quantum circuit is iteratively updated by a classical optimizer to minimize a cost function that encodes the computational task. This learning-based framework allows VQAs to account for the limitations of current noisy quantum processors \cite{Cerezo_VQA_Review_2021,Wang_VQA_Review_2026}. Their potential has already been demonstrated  in various applications, including simulations \cite{Yuan2_VQAs_simulation_2019,Yao_ADAPT_VQA_2021,Zhang_ADAPT_Simulation_2023,Zhang_ADAPT_Simulation_2023,Endo_VQA_2020,Romero_UCC_2019}, finding ground and excited states of molecules \cite{Peruzzo_VQE_Photons_2014,Nakanishi_VQE_2019,Parrish_VQE_2020}, and approximately solving combinatorial optimization problems \cite{Wang_FermionicQAOA_2018,Wurtz_MaxCut_QAOA_2021,Zhou2020PRX}. While VQAs were originally tailored to near-term devices \cite{Wang_VQA_Review_2026}, recent works have integrated variational learning with error mitigation and error correction techniques, paving the way for practical applications in the early fault-tolerant era \cite{Endo_VQA_QEC_2021,Xu_VCC_QEC_2021,Strikis_learning_based_QEM_2021,Ravi_variational_error_mitigation_2022,Cao_variational_WEC_2022,Shao_variational_QEC_2026,Perlin_FT_QA_2026}. 

The quantum approximate optimization algorithm (QAOA) \cite{Farhi_QAOA_2014} is a widely studied instance of VQAs for solving classical combinatorial optimization problems \cite{Liang_QAOA_Max2SAT_2020,Zhou2020PRX}. In its canonical form, $p-$QAOA utilizes a sequence of $2p$ alternating parameterized unitary operations, generated either by a problem Hamiltonian $H_C$, which adds relative phases between states, or by a mixer Hamiltonian $H_M$ that mixes quantum information amongst states. This alternating structure drives the system to the ground state of the cost Hamiltonian $H_C$ that encodes the computational problem.

Recent works have highlighted the potential of QAOA and its variants (see Ref.~\cite{Blekos2024Review} for a review) for near-term applications. Shallow QAOA circuits have non-trivial performance guarantees on certain problems \cite{Wurtz_MaxCut_QAOA_2021}. Moreover, there exist applications on existing quantum processors for solving combinatorial optimization problems and finding ground states \cite{Shaydulin_QAOA_Np200_2023, Barrera_LinearRampQAOA_2025,Leontica_SK_2024,He_QAOA_EC_2025,Google_QAOA_NonPlanarGraphs_2021,Pagano_QAOA_LRI_2020}. Despite these advances, assessing the quantum advantage of QAOA for large-scale problems requires understanding how its algorithmic performance and resource demands change with increasing problem size and complexity \cite{Lotshaw_QAOA_Scaling_2022}.

Nonstabilizerness -- also referred to as "magic"-- of quantum states is regarded as a key quantum resource necessary to unlock quantum advantage \cite{Leone_SRE_2022}. Stabilizer states are generated by Clifford operations and admit efficient classical simulation \cite{Aaronson_StabilizerStates_2004}. However, preparing states beyond this class requires additional resources, which are quantified by magic. Therefore, understanding and quantifying magic of quantum states is of fundamental importance. Recent studies have  shown that the stabilizer R\'enyi entropy (SRE) of a quantum state, which is evaluated through the expectation values of Pauli strings in that state, serves as a good magic monotone from a resource theory perspective \cite{Leone_SRE_2022,Leone_SREs_good_monotones_2024}. Moreover, it is experimentally accessible via randomized measurements \cite{Leone_SRE_2022}. 

Recent efforts to characterize the generation and distribution of magic have spanned quantum many-body systems \cite{Collura_Magic_FGS_2026,Liu_Many_Body_Magic_2022,Lopez_SRE_XXZ_2024,Russomanno_SRE_XXZ_2025,Bera_Magic_SYK_2025,Zhang_SRE_SYK_2026} and quantum circuits \cite{Turkeshi_Magic_Random_Circuits_2025,Zhang_magic_random_2026,Phase_Transition_Magic_Niruoula_2024}, with particular interest in understanding its interplay with entanglement \cite{Gu_HS_Separation_2025,Viscardi_SRE_Ent_2026,Dowling_Magic_Ent_2026,Szombathy_Magic_Ent_Fluctuations_2025} and its connection to classical simulation complexity \cite{Gonzalez_Pauli_Path_2025}. 
For instance, studies of magic in the presence of noise have revealed phase transitions in random stabilizer codes subject to coherent errors \cite{Phase_Transition_Magic_Niruoula_2024}, as well as conditions under which local observables can be efficiently evaluated using classical methods \cite{Gonzalez_Pauli_Path_2025}. In the context of VQAs, stabilizer circuits have been leveraged to develop parameter initialization strategies for the variational quantum eigensolver \cite{Ravi_CAFQA_2023} and QAOA \cite{Bharadwaj_SPIQ_2026}. A complementary direction is to characterize how magic grows in these algorithms and understand its role in quantum optimization. In particular, Ref.~\cite{Capecci_magic_QAOA_2025} examines QAOA applied to the Sherrington-Kirkpatrick model, revealing a magic barrier between the initial and solution states that reaches its maximum near the midpoint of the circuit. While this work establishes important features of magic generation in QAOA, the extent to which the dynamics and scaling of magic are governed by the properties of the underlying optimization problem, particularly its classical hardness, remains largely unexplored.

In this work, we elucidate the interplay between classical hardness and magic in QAOA circuits for solving Maximum Satisfiability (MAX SAT) problems. MAX SAT is particularly well suited for this investigation, as it provides a family of problem instances with tunable classical computational hardness~\cite{Santra_Max2SAT_108Qubits_2014,Fernandez_2SAT_2001}. Specifically, we examine magic generated in these circuits from three perspectives: (i) its dynamics, which reveal the existence of a magic barrier; (ii) the scaling with problem size of this magic barrier; and (iii) the structure of the Pauli spectrum. 
Our analysis of magic dynamics reveals a magic barrier, defined as the maximum magic attained during circuit evolution, whose location shifts from the end of the circuit toward its midpoint as classical problem hardness increases. We further examine the scaling of the magic barrier between the initial and solution states in QAOA and find that it follows a volume law, with a slope that depends on problem hardness. Finally, we show that classical problem hardness plays a crucial role in shaping the structure of the Pauli spectrum, whose fourth moment determines the SRE. We use a variational model to capture how the spectrum depends on system size and hardness. Our results establish a direct relation between the magic profile within QAOA and the classical hardness of the computational problem.

The remainder of the manuscript is structured as follows. Sec.~\ref{Section:BackGround} reviews QAOA, introduces the MAX SAT problem, and presents SRE as a quantitative measure of magic.
In Sec.~\ref{Section:QAOA_circuits}, we discuss the technical implementation of QAOA circuits, and outline the training protocol. The results of our work are presented in Sec.~\ref{Sec:Results}, where we examine the QAOA magic profile across magic dynamics (Sec.~\ref{Section:results_magic_dynamics_numerics}), magic scaling (Sec.~\ref{Section:magic_scaling_numerics_results}), and Pauli spectrum distribution (Sec.~\ref{Section:results_spectrum}). Finally, Sec.~\ref{Section:Discussion} summarizes our findings and discusses potential future directions.

\section{Background}
\label{Section:BackGround}

\subsection{QAOA}
\label{Section:QAOA_Background}
In QAOA \cite{Farhi_QAOA_2014}, problems are formulated using a cost Hamiltonian $H_C$, which is, by construction, diagonal in the computational basis. The objective of the algorithm is to identify configurations that represent the ground state of $H_C$ and encode the solutions to the computational problem.
The canonical $p$-QAOA (QAOA of depth $p$) ansatz takes the form:
\begin{equation}
\ket{\psi_p(\vec{\boldsymbol{\beta}}_p, \vec{\boldsymbol{\gamma}}_p)} 
= \left( \prod_{\ell=1}^{p} e^{-i \beta_{\ell} H_M} e^{-i \gamma_{\ell} H_C} \right) \ket{\Psi_0},
\label{Eq:VariationalStatevector}
\end{equation}
where $\ket{\Psi_0}$ is the initial state. Here, we consider that to be the equal superposition over all computational basis states, although different states have also been considered \cite{Blekos2024Review}. Altogether, the ansatz is specified by $2p$ variational parameters, collected into the vectors $\vec{\boldsymbol{\beta}}_p = (\beta_1, \beta_2, \ldots, \beta_p)$ and $\vec{\boldsymbol{\gamma}}_p = (\gamma_1, \gamma_2, \ldots, \gamma_p)$. Each layer $\ell \leq p$ consists of one unitary $e^{-i \gamma_{\ell} H_C}$ that applies phase shifts to the computational basis states, followed by the mixer unitary $e^{-i \beta_{\ell} H_M}$, which enables exploration of the solution space.
Here, we use the canonical choice $H_M = \sum_{j=1}^{N} \sigma^x_j$, where $\sigma^x_j$ denotes the Pauli-$X$ operator acting on qubit $j$. The cost Hamiltonian $H_C$ encodes the MAX SAT problem, as detailed in Sec.~\ref{Section:Max 2-SAT}.

The variational parameters are updated using classical optimization techniques by minimizing the expectation value of $H_C$:  
\begin{equation}
F_p(\vec{\boldsymbol{\beta}}_p, \vec{\boldsymbol{\gamma}}_p) 
= \bra{\psi_p(\vec{\boldsymbol{\beta}}_p, \vec{\boldsymbol{\gamma}}_p)} 
H_C 
\ket{\psi_p(\vec{\boldsymbol{\beta}}_p, \vec{\boldsymbol{\gamma}}_p)}.
\label{Eq:VariationalCostFunction}
\end{equation}
For a given $p$-QAOA, the classical optimizer identifies the optimized parameters
\begin{equation}
    ( \vec{\boldsymbol{\beta}}^*_p , \vec{\boldsymbol{\gamma}}^*_p) = \arg\min_{\vec{\boldsymbol{\beta}_p}, \vec{\boldsymbol{\gamma}}_p} F_p(\vec{\boldsymbol{\beta}_p}, \vec{\boldsymbol{\gamma}}_p).
\end{equation}
The algorithmic performance is evaluated using the approximation ratio:
\begin{equation}
r = \frac{E_{\max} - F_p(\vec{\boldsymbol{\beta}}_p, \vec{\boldsymbol{\gamma}}_p)}{E_{\max} - E_{\min}},
\end{equation}
where $E_{\min}$ and $E_{\max}$ represent the minimum and maximum eigenvalues of $H_C$ and the denominator $E_{\max}-E_{\min}$ normalizes the ratio such that $0 \leq r \leq 1$. The approximated solution becomes optimal when $r=1$, which is achieved asymptotically as $p \rightarrow \infty$.

\subsection{SAT and MAX SAT Problems}
\label{Section:Max 2-SAT}
Satisfiability problems belong to the class of combinatorial decision problems. They involve determining whether there exists an assignment of $N$ binary variables $\{x_i\}^N_{i=1}$, that satisfies $M$ constraints, also known as clauses $\{C_m\}^M_{m=1}$ \cite{Santra_Max2SAT_108Qubits_2014}. Instances of these problems are typically expressed in conjunctive normal form
\begin{equation}
C_1 \land C_2 \land \dots \land C_M.
\label{Eq:CNF}
\end{equation}
For $K$-SAT, each clause is a logical OR operation of $K$ literals, where a literal is either a Boolean variable or its negation. Depending on the variable assignment, each clause can evaluate to TRUE or FALSE. While $K$-SAT asks whether there exists an assignment that satisfies all clauses, its optimization counterpart, MAX $K$-SAT, seeks an assignment that maximizes the number of satisfied clauses, or equivalently, minimizes the number of unsatisfied clauses.

The computational hardness of SAT problems has been studied extensively \cite{Fernandez_2SAT_2001} and is typically quantified through the clause density
\begin{equation}
    \alpha = \frac{M}{N}.
\end{equation}
Intuitively, for a fixed number of variables, it is difficult to satisfy all clauses as the number of clauses increases. For 2-SAT, there is a known phase transition at $\alpha=\alpha_c=1$. For $\alpha<\alpha_c$, the problem is easier to solve, meaning that multiple configurations of variables satisfy all clauses. However, for $\alpha>\alpha_c$, the number of satisfying clauses decreases, signifying a phase transition.

In this work, we leverage MAX 2-SAT---and its translation to a quantum Hamiltonian~\cite{Farhi_QC_AQC_2000}---to study the magic properties of QAOA. As a first step, the binary variables $x_i$ are mapped to the eigenstates $\ket{x_i}$ of the Pauli-$Z$ operator $\sigma^z_i$ that acts on qubit $i$. This yields the correspondence
\begin{equation}
\frac{I - \sigma^z_i}{2} \ket{x_i} = x_i \ket{x_i}.
\end{equation}
Next, the variable $\nu^{m}_{i}$ is introduced to indicate whether the literal $x_i$ in clause $C_m$ is unnegated $(\nu^{m}_{i}=+1)$, negated $(\nu^{m}_{i}=-1)$, or absent $(\nu^{m}_{i}=0)$. Under these conventions, the Hamiltonian corresponding to each clause can be written as
\begin{equation}
H_{C_m} = \frac{I-\nu^{m}_{i_1}\sigma^z_{i_1}}{2} \frac{I-\nu^{m}_{i_2}\sigma^z_{i_2}}{2}.
\end{equation}
The Hamiltonian of the full problem is obtained by summing the Hamiltonians of the individual clauses
\begin{equation}
H_C = \sum^M_{m=1} H_{C_m},
\label{Eq:ProblemHamiltonian1}
\end{equation}
with the eigenvalues corresponding to the number of unsatisfied clauses. As a last note, the Hamiltonian in Eq.~\eqref{Eq:ProblemHamiltonian1} can be interpreted (up to a constant energy shift) as an Ising Hamiltonian on a graph $G=(V,E)$ with vertex set $V$ and edge set $E$:
\begin{eqnarray}
\label{Eq:Max_2SAT_Ising}
H_C &=& \sum_{j \in V} h_j \sigma^{z}_j + \sum_{(i,j) \in E}w_{ij}\sigma^{z}_i\sigma^{z}_j, \\
h_{j} &=& -\frac{1}{4}\sum^{M}_{m=1}\nu^{m}_{j}, \ \ \ 
w_{ij} = \frac{1}{4} \sum^M_{m=1}\nu^{m}_{i}\nu^{m}_{j} \nonumber.
\end{eqnarray}

\subsection{Stabilizer Rényi Entropy}
\label{Section:SRE_Background}
The SRE \cite{Leone_SRE_2022,Turkeshi_Pauli_Spectrum_2025}  of a pure state $\ket{\Psi}$, such as the one generated by the QAOA ansatz in Eq.~\eqref{Eq:VariationalStatevector}, is defined as
\begin{equation}
    M_{q}(\ket{\Psi}) = \frac{1}{1-q} \ln \left[ \sum_{P \in \mathcal{P}_N} \frac{\bra{\Psi}P\ket{\Psi}^{2q}}{2^N} \right],
    \label{Eq:SRE_given_a}
\end{equation}
where $\mathcal{P}_N = \{ P_1 \otimes P_2 \otimes \cdots \otimes P_N \mid P_i \in \{I, \sigma^{x}, \sigma^{y}, \sigma^{z}\} \}$ is the quotient Pauli group of $N$ qubits containing all $+1$ phases. We refer to the set of expectation values $\{\bra{\Psi}P\ket{\Psi}, P \in \mathcal{P}_N \}$ as the Pauli spectrum. SRE quantifies the \textit{non-stabilizerness} of $\ket{\Psi}$, i.e., its deviation from the set of stabilizer states. Stabilizer states are those that can be prepared using only Clifford operations and therefore can be simulated on a classical computer, according to the Gottesman–Knill theorem \cite{Aaronson_StabilizerStates_2004}.

In this work, we focus on the case $q= 2$. We denote by $M^{\ell,p}_2(N,\alpha)$ the magic of the state generated by a $p$-QAOA with parameter vectors $\vec{\boldsymbol{\beta}}_p$ and $\vec{\boldsymbol{\gamma}}_p$, following the application of the unitary $
\prod_{j=1}^{\ell} e^{-i \beta_j H_M} e^{-i \gamma_j H_C}$ to the initial state $\ket{\Psi_0}$. This metric allows us to study the dynamics of magic within a $p$-QAOA. We also investigate how the magic barrier scales with system size. To this end, we complement $M^{\ell,p}_2(N,\alpha)$ with the metric $M^p_2(N,\alpha)$, which captures the maximum magic generated across all layers $\ell \leq p$ of a $p$-QAOA:
\begin{equation}
    M^p_2(N,\alpha) = \max_{\ell \leq p} M^{\ell,p}_2(N,\alpha).
\end{equation}

Exact evaluation of Eq.~\eqref{Eq:SRE_given_a} becomes computationally intractable as the system size $N$ increases, since the number of Pauli operators grows exponentially as $4^N$. This necessitates approximate methods that accurately estimate the exact SRE. In this work, we compute $M^{\ell,p}_2(N,\alpha)$ exactly for $N \leq 12$ by evaluating all $4^N$ expectation values. For larger system sizes, we employ the perfect sampling protocol introduced in Ref.~\cite{Lami_Sampling_SRE_2023}. Using this approach, $M^{\ell,p}_2(N,\alpha)$ is estimated as the mean of 10 independent trials, each consisting of $10^3$ samples. We use repeated sampling to account for the variance across different trials \cite{Lami_Sampling_SRE_2023}.

\section{Implementation of QAOA circuits}
\label{Section:QAOA_circuits}
We perform statevector simulations of QAOA circuits for system sizes up to $N=14$. Specifically, we consider two QAOA settings, which we refer to as random and optimized QAOA. In the random setting (rand-QAOA), we simulate circuits with randomly selected variational parameters. Although these circuits do not solve the optimization problem, they enable comparison with analytical benchmarks for magic, as discussed in Sec.~\ref{Sec:Results}. In the optimized setting (opt-QAOA), we optimize the variational parameters to minimize the cost function, as described in Sec.~\ref{Section:QAOA_Background}, using the training protocol described in Ref.~\cite{arapantonis_entanglement_2026}. For $p=1$, the cost function is evaluated on a grid, and the optimization is initialized from multiple grid points with low cost values. For $p=2$, the initial guesses are generated from the $p=1$ optimized parameters, combined with a grid search for the new angles $\beta_2$ and $\gamma_2$. The optimization is similarly initialized from points with low cost. For $p \geq 3$, the optimization is initialized from a single point using either the \texttt{INTERP} \cite{Zhou2020PRX} or the bilinear methods \cite{Lee2023InitializationStrategy}, depending on which yields a lower cost. In all cases, bounded optimization for all $2p$ variational parameters of the $p$-QAOA is carried out using the \texttt{Scipy} library with the classical optimizer \texttt{L-BFGS-B}, setting \texttt{ftol} = $10^{-6}$ and \texttt{maxiter} = 3000. This training protocol achieves an approximation ratio of at least 0.99 in most of the cases considered.

The bounded optimization for opt-QAOA and selection of variational parameters for rand-QAOA circuits are performed within the same parameter intervals. A simple choice would be to restrict $\beta_j$ and $\gamma_j$ to any interval of length $2\pi$, since $H_C$ and $H_M$ have integer eigenvalues. However, the symmetry of the cost function in Eq.~\eqref{Eq:VariationalCostFunction} allows us to further restrict the domain for $\beta_j$. Specifically, the cost function is invariant under the transformation $\beta_j \rightarrow \beta_j + \pi$, allowing $\beta_j$ to be confined to any interval of length $\pi$. Therefore, we choose $\beta_j \in [0, \pi)$ and $\gamma_j \in [0, 2\pi)$.

\section{Magic in \MakeLowercase{opt}-QAOA and \MakeLowercase{rand}-QAOA}
\label{Sec:Results}
In this section, we examine magic in QAOA from three perspectives. First, we simulate the magic dynamics, $M^{\ell,p}_{2}(N,\alpha)$, to study how magic evolves across layers $\ell \leq p$ of QAOA with depth $p$. As we see in Sec.~\ref{Section:results_magic_dynamics_numerics}, this reveals a peak in magic, $M^{p}(N,\alpha)$, at different points in the dynamics. We then investigate the scaling of that peak as a function of clause density and system size in Sec.~\ref{Section:magic_scaling_numerics_results}. Finally, in Sec.~\ref{Section:results_spectrum}, we analyze the distribution of the Pauli spectrum, which defines SRE according to Eq.~\eqref{Eq:SRE_given_a}, and propose a variational model to describe it.

We investigate magic along these three axes for both rand-QAOA and opt-QAOA circuits, as defined in Sec.~\ref{Section:QAOA_circuits}. The random setting provides a natural starting point.
In particular, magic can be studied for states drawn from different random ensembles, such as Haar-random states or typical quantum states (TQSs), using well-developed analytical tools \cite{Turkeshi_Pauli_Spectrum_2025}. As we show later, the results for rand-QAOA are in agreement with these benchmarks in the limit of large clause density and deep QAOA circuits. Moreover, we show that magic scaling in rand-QAOA circuits provide an upper bound to the corresponding scaling in opt-QAOA. A similar correspondence has been identified for entanglement in QAOA \cite{Dupont_Entanglement_QAOA_2022,arapantonis_entanglement_2026}. More specifically, both opt-QAOA and rand-QAOA circuits exhibit volume-law scaling entanglement with system size, but with different growth rates. Therefore, rand-QAOA provides a useful baseline for understanding magic in opt-QAOA circuits.

We perform the analysis on a dataset of MAX 2-SAT instances with system sizes $6 \leq N \leq 14$ and clause densities $\alpha \leq 6$. This dataset allows us to examine magic behavior in QAOA for both easy and hard problems, as well as the transition at $\alpha=\alpha_c$. For each $(N,\alpha)$, we generate 50 distinct problem instances, and we select the clauses at random. No clause is repeated within a given problem instance.

\subsection{Magic dynamics}
\label{Section:results_magic_dynamics_numerics}
The initial equal-superposition state is a stabilizer state and therefore has vanishing magic. Since each application of cost and mixer unitaries consists of non-Clifford operations, magic is generated as the QAOA circuit evolves. Here, we examine how these dynamics depend on the clause density $\alpha$ and QAOA depth $p$.
\subsubsection{\textup{rand-QAOA}}
\label{Section:results_magic_dynamics_numerics_random_qaoa}
\begin{figure}[t!]
\centering
\includegraphics[width=0.46\textwidth,keepaspectratio]{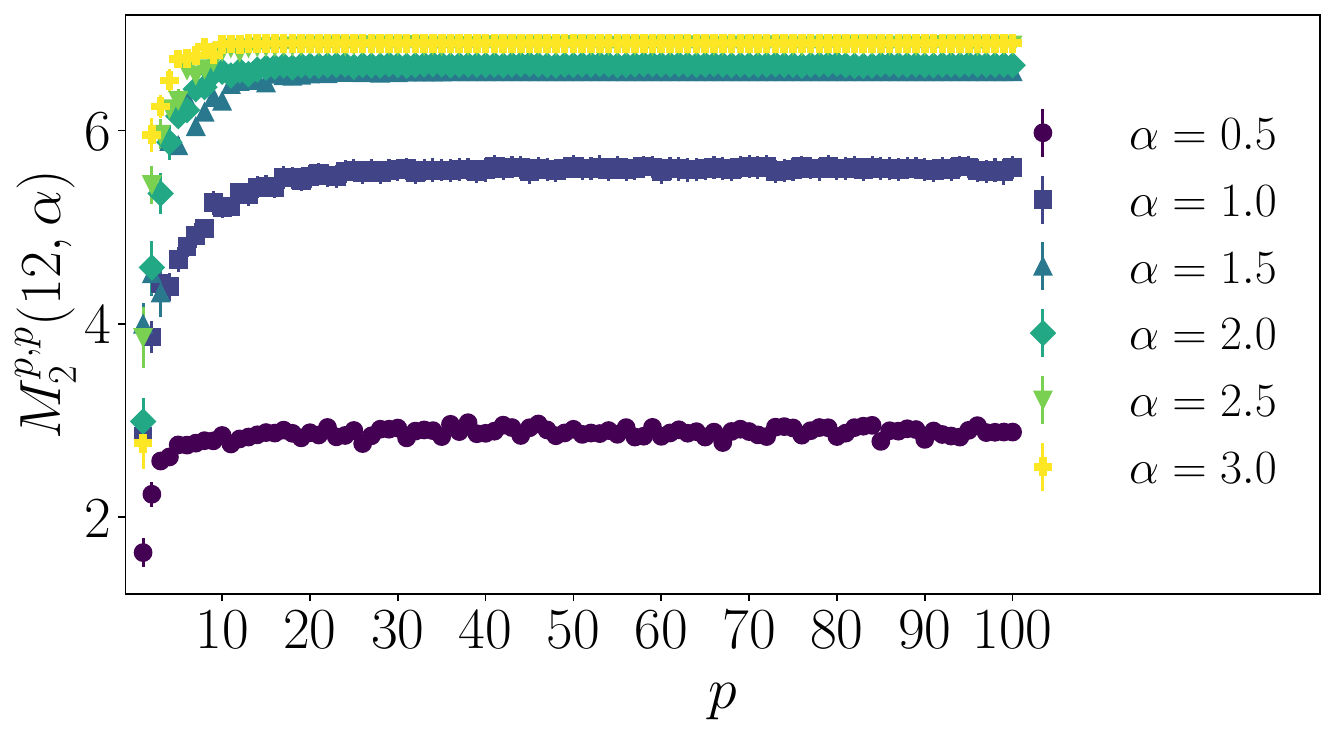}
\caption{Numerical simulations of magic dynamics at the end of rand-QAOA circuits for $N=12$. Error bars represent the standard error of the mean across 50 problems and are smaller than the marker size. SRE increases with QAOA depth $p$ until it saturates at large $p$, with the limiting value depending on the clause density.}
\label{Fig:sre_growth_random_qaoa}
\end{figure}

We first consider the dynamics of magic at the end of a rand-QAOA circuit as a function of the QAOA depth $p$. The results for a fixed system size $N=12$ and several clause densities are shown in Fig.~\ref{Fig:sre_growth_random_qaoa}. For every clause density considered, $M^{p,p}_{2}(N=12,\alpha)$ grows with QAOA depth before approaching a plateau. This pattern shows that as more QAOA layers are added, nonstabilizerness builds up, but eventually reaches a point where increasing the circuit depth has little effect on the amount of magic. Entanglement exhibits a similar behavior in rand-QAOA circuits \cite{Dupont_Entanglement_QAOA_2022}.

Although this qualitative trend remains consistent across all clause densities considered here, the saturation value depends on the specific clause density. This behavior can be qualitatively explained by examining MAX 2-SAT through the lens of the Ising Hamiltonian in Eq.~\eqref{Eq:Max_2SAT_Ising}. For a fixed system size, an increase in clause density yields greater connectivity among qubits within the effective graph. We hypothesize that this increased connectivity generates more magic across the system, and investigate this hypothesis systematically in Sec.~\ref{Section:magic_scaling_numerics_results}. This analysis connects the structure of the computational problem to the non-classical resources required to solve it, which is relevant for assessing the limitations of classical approaches to simulating quantum states, according to the Gottesman–Knill theorem \cite{Aaronson_StabilizerStates_2004}.

\subsubsection{\textup{opt-QAOA}}
\label{Sec:magic_dynamics_optimized_QAOA}
\begin{figure}[t!]
\centering
\includegraphics[width=0.5\textwidth,keepaspectratio]{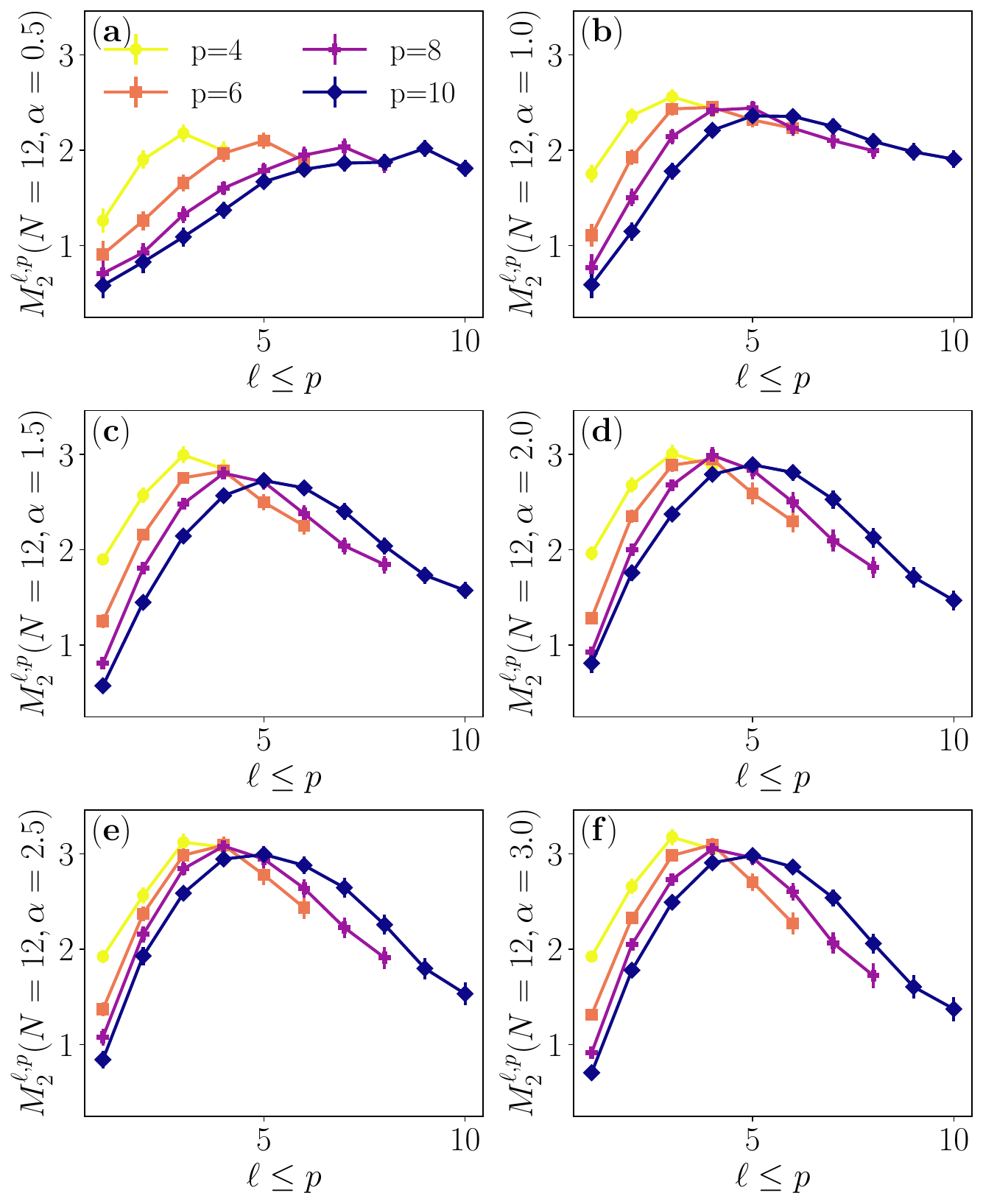}
\caption{Magic dynamics in opt-QAOA circuits for $N=12$. In each panel (a)–(f), the clause density is fixed, and the magic is shown as a function of QAOA layer $\ell \leq p$ for different QAOA depths. Error bars represent the standard error of the mean across 50 problems. The results indicate that the position of maximum magic changes with clause density.}

\label{Fig:magic_dynamics_optimized_qaoa}
\end{figure}

Building on the analysis of rand-QAOA in the previous section, we now investigate magic dynamics in opt-QAOA circuits. In addition to examining the effect of increasing QAOA depth, as in the rand-QAOA case, we study how magic evolves across intermediate layers as a function of problem hardness. This analysis allows us to track how magic changes as QAOA approaches the solution states.

We first examine the dependence of magic dynamics on clause density $\alpha$ for a fixed system size $N=12$, as shown in Fig.~\ref{Fig:magic_dynamics_optimized_qaoa}. At low clause densities, magic increases during the early layers and reaches its maximum near the end of the circuit. As $\alpha$ increases, the location of maximum magic shifts toward the middle of the circuit, approaching $\ell \approx p/2$. A possible explanation for this behavior lies in the changing structure of the solution landscape with clause density. At low $\alpha$, problem instances typically admit a relatively large number of satisfying assignments, whereas increasing $\alpha$ reduces the fraction of satisfying assignments and modifies the distribution of low-energy configurations. 
Thus, at low $\alpha$, the final state may be a superposition of many states resulting in high magic. For harder problems with very few solution states, however, the final state of opt-QAOA is likely to have low magic, suggesting that magic may peak at an intermediate point in the circuit. Although this interpretation remains qualitative, the observed shift demonstrates that the dynamics of magic depend on the structure of the underlying optimization problem. Notably, a mid-circuit peak in magic was previously reported for the Sherrington-Kirkpatrick model in Ref.~\cite{Capecci_magic_QAOA_2025}. Our findings indicate that this behavior is not uniform across problem instances, with both the presence and location of the peak depending on clause density.

We next investigate the dependence of magic dynamics on QAOA depth $p$. Across panels (a)–(f) of Fig.~\ref{Fig:magic_dynamics_optimized_qaoa}, we observe that the average maximum magic remains approximately constant as the circuit depth increases, exhibiting only a slight decrease in most cases. This behavior is consistent with the findings of Ref.~\cite{Capecci_magic_QAOA_2025} for the Sherrington-Kirkpatrick model, suggesting that increasing circuit depth does not necessarily require generating greater nonstabilizerness. However, the magnitude of the maximum magic exhibits a clear dependence on clause density, indicating that the underlying problem structure plays an important role in determining the nonstabilizerness generated during optimization. We investigate this dependence systematically in Sec.~\ref{Section:magic_scaling_numerics_results}.

\subsection{Magic scaling}
\label{Section:magic_scaling_numerics_results}

\begin{figure}[t!]
\centering
\includegraphics[width=0.46\textwidth,keepaspectratio]{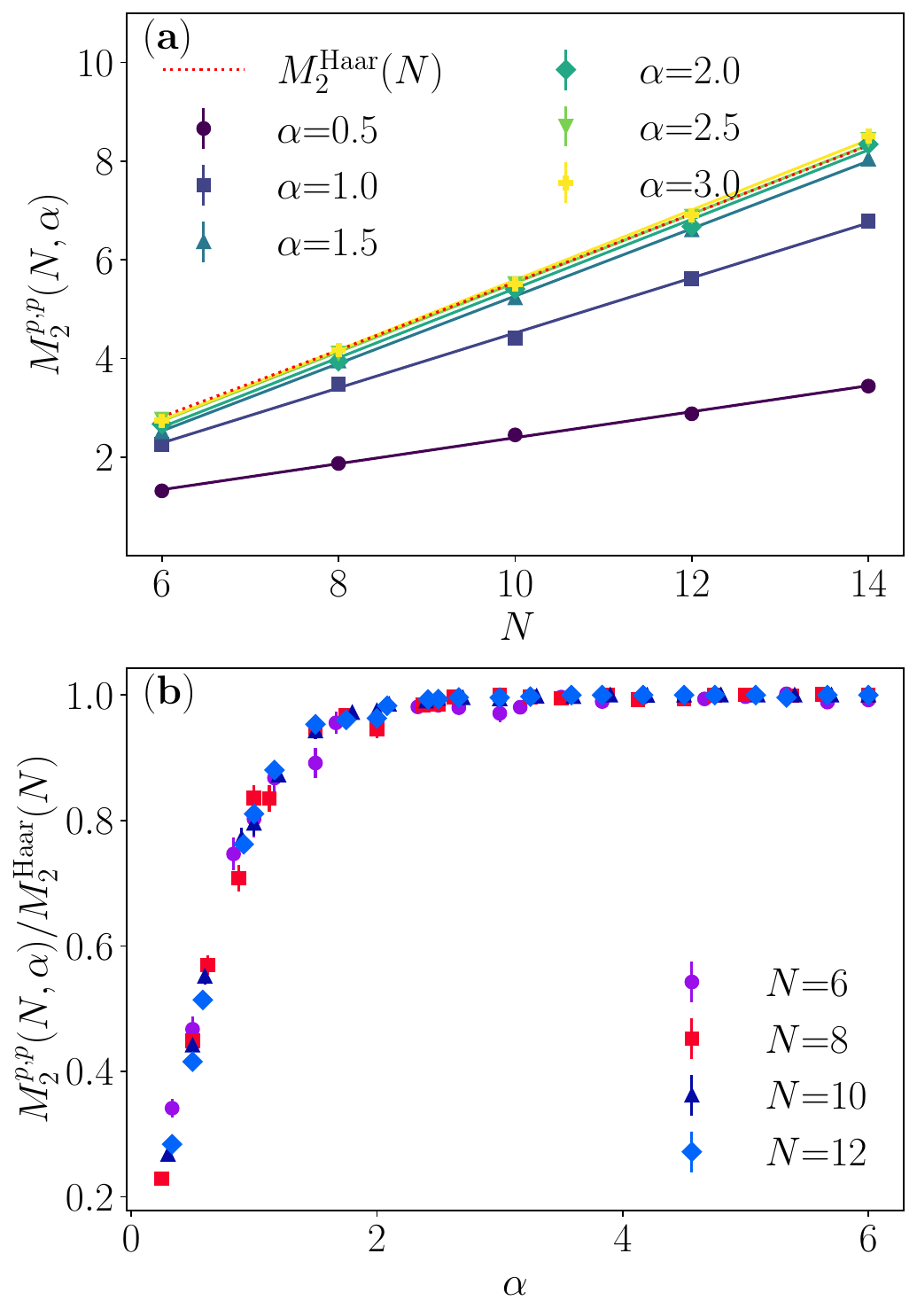}
\caption{Numerical simulations of maximum magic scaling in deep rand-QAOA circuits ($p=10^2$) as a function of system size and clause density. (a) The scaling behavior with system size for fixed clause densities, with solid lines representing the linear fit to the data. (b) The magic as a function of clause density for all system sizes considered here. In both panels, error bars represent the standard error of the mean across 50 problems and are typically smaller than the marker size. Magic exhibits volume-law scaling with a slope that depends on the clause density.}
\label{Fig:magic_scaling_random_qaoa}
\end{figure}
In the previous section, we identified the QAOA layer $\ell \leq p$ with maximum magic for different QAOA circuits of depth $p$. Here, we investigate how this maximum scales with system size and clause density for a given choice of QAOA depth.
\subsubsection{\textup{rand-QAOA}}
\label{Section:magic_scaling_numerics_random_results}

We begin by examining the maximum magic scaling in the rand-QAOA setting. As shown in Fig.~\ref{Fig:sre_growth_random_qaoa}, magic typically increases monotonically and approaches a constant value as $p \rightarrow \infty$, which we approximate with $p=10^2$. The numerical simulations for the converged values are shown in Fig.~\ref{Fig:magic_scaling_random_qaoa}(a). We observe good agreement between the numerical simulations and the linear model we fit, with a slope that depends on the clause density. Notably, the trendline fit to the numerical data shifts slightly in the large-clause-density regime, indicating convergent behavior, consistent with Fig.~\ref{Fig:sre_growth_random_qaoa}. Our numerical analysis reveals a volume-law scaling of nonstabilizerness that depends on problem hardness.

As the scaling behavior changes only slightly for $\alpha \gg \alpha_c$, we compare this regime with analytical benchmarks. Previous studies of entanglement have established a connection between QAOA states and Haar-random states~\cite{Dupont_Entanglement_QAOA_2022}. Drawing on this connection, we compare our numerical results with the magic $M^{\text{Haar}}_2(N)$ of Haar-random states, which is self-averaging~\cite{Turkeshi_Pauli_Spectrum_2025}:
\begin{equation}
M^{\text{Haar}}_q(N) = \frac{1}{1-q} \ln \left( \frac{1}{d} + \frac{2(d-1)\Gamma(q+\frac{1}{2})\Gamma(\frac{d+3}{2})}{d\sqrt{\pi}\Gamma(\frac{2q+d+1}{2})}\right),
\label{Eq:Magic_Haar}
\end{equation}
where $d=2^N$ is the dimension of the Hilbert space and $\Gamma(x)$ is the gamma function. We find excellent agreement with the Haar random state benchmark in the large-clause-density regime. Furthermore, we observe that the slopes of the linear fits increase with clause density and approach $\ln 2$, consistent with the slope of the Haar benchmark $M^{\text{Haar}}_2(N) \approx N\ln 2 - \ln 4$. This comparison of magic indicates that QAOA states exhibit properties similar to those of Haar-random states only in the limit of large clause density. This suggests that certain computational regimes may allow one to leverage Haar-random-state descriptions to analytically predict features of QAOA~\cite{Turkeshi_Pauli_Spectrum_2025}. We leave this analysis for future work.

Thus far, we have examined the scaling of magic with system size at fixed clause densities. We now investigate its dependence on clause density for different system sizes. Numerical simulations for system sizes up to $N=12$ are shown in Fig.~\ref{Fig:magic_scaling_random_qaoa}(b). To facilitate comparison across different system sizes, we normalize the vertical axis with the magic of Haar states $M^{\text{Haar}}_2(N)$, according to Eq.~\eqref{Eq:Magic_Haar}. To a good approximation, the data collapse onto a single function of clause density. This collapse separates the dependence of magic on system size from its dependence on problem structure. Specifically, the scaling law follows the Haar-state magic scaling, multiplied by a coefficient set by problem hardness that approaches one only at large clause densities. These results may provide a starting point for analytical derivations of magic scaling in rand-QAOA.

\subsubsection{\textup{opt-QAOA}}
\label{Section:magic_scaling_numerics_optimized_results}
\begin{figure}[t!]
\centering
\includegraphics[width=0.46\textwidth,keepaspectratio]{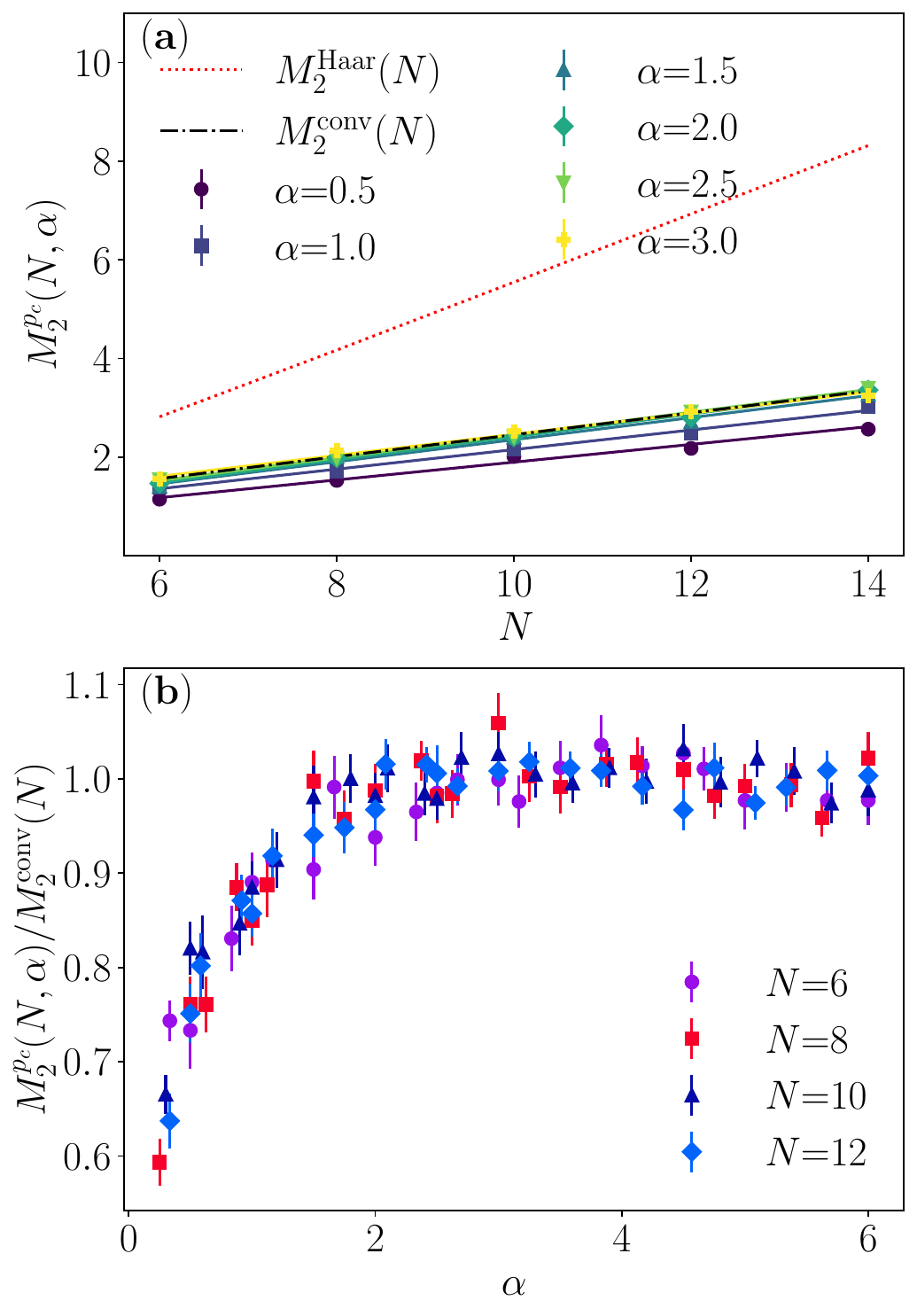}
\caption{Numerical simulations of maximum magic scaling in opt-QAOA circuits as a function of system size and clause density. The analysis is performed at depth $p=p_c$ with approximation ratio $r \geq 0.99$ and at layer $\ell \leq p_c$ with maximum SRE. (a) The scaling behavior with system size for fixed clause densities. (b) The magic as a function of clause density for all system sizes considered here. In both panels, error bars represent the standard error of the mean across 50 problems. Magic exhibits volume-law scaling with a slope that depends on the clause density.}
\label{Fig:magic_scaling_optimized_qaoa}
\end{figure}

We now turn to the scaling of maximum magic in opt-QAOA. To ensure a consistent comparison across all clause densities and system sizes examined, we study magic at the smallest QAOA depth $p=p_c$, where the average approximation ratio $r\geq0.99$, ensuring the algorithm has reached a high-quality solution. If such convergence is not observed for a given $(N, \alpha)$, the corresponding data points are omitted from the figures in this section. For each system size and clause density, we characterize the maximum magic generated during the circuit by identifying the layer $\ell \leq p_c$ where the average magic is maximized.

The scaling analysis with system size for some selected clause densities is shown in Fig.~\ref{Fig:magic_scaling_optimized_qaoa}(a). As in the rand-QAOA case, the data reveal volume-law scaling that depends on problem hardness. For harder problems ($\alpha \gg \alpha_c$), the required magic displays a converging behavior, mirroring the trends seen in Fig.~\ref{Fig:magic_scaling_random_qaoa}(a). However, the slope of the linear fit in that regime is $\approx 0.22$, which is lower than that of rand-QAOA in Fig.~\ref{Fig:magic_scaling_random_qaoa}(a). Notably, the saturation value remains substantially below that of Haar-random states and deep rand-QAOA circuits, indicating that opt-QAOA can achieve high-quality solutions to MAX 2-SAT while generating considerably less magic.

We now investigate the scaling behavior across arbitrary clause densities. As in Sec.~\ref{Section:magic_scaling_numerics_random_results}, 
we normalize the maximum magic by the large-clause-density scaling $M^{\mathrm{conv}}_2(N)$, which is estimated from the numerical data. Specifically, for each system size $6 \leq N \leq 12$, we average the magic obtained from the numerical simulations over instances with clause density $\alpha > 3$, where convergence to the asymptotic scaling is already approximately achieved [see Fig.~\ref{Fig:magic_scaling_optimized_qaoa}(a)]. We then perform a linear fit to approximate the scaling at large clause densities
\begin{equation}
    M^{\mathrm{conv}}_2(N) = \gamma N + \delta.
\end{equation}
As shown in  Fig.~\ref{Fig:magic_scaling_optimized_qaoa}(b), the normalized data approximately collapse onto a single function. However, compared with the rand-QAOA results in Fig.~\ref{Fig:magic_scaling_random_qaoa}(b), the convergence behavior is characterized by a larger spread of the data points. This variability may be partially attributed to the training protocol and convergence criterion used here. We define convergence as achieving a high approximation ratio, which can occur in optimization problems such as MAX 2-SAT even when the QAOA state is a superposition of excited states whose energies are close to the ground-state energy. A higher approximation ratio or a different criterion, such as ground-state fidelity, more stringently distinguishes the ground state from such near-excited states, and future investigation should explore whether that reduces the observed variability. Nevertheless, normalized magic for both rand-QAOA and opt-QAOA collapses to a single function, suggesting similar underlying mechanisms. This result provides a method to estimate a priori the average quantum resources, measured by nonstabilizerness, required to solve MAX 2-SAT instances across clause densities and system sizes.

\subsection{Pauli Spectrum}
\label{Section:results_spectrum}

\begin{figure}[t!]
\centering
\includegraphics[width=0.5\textwidth,keepaspectratio]{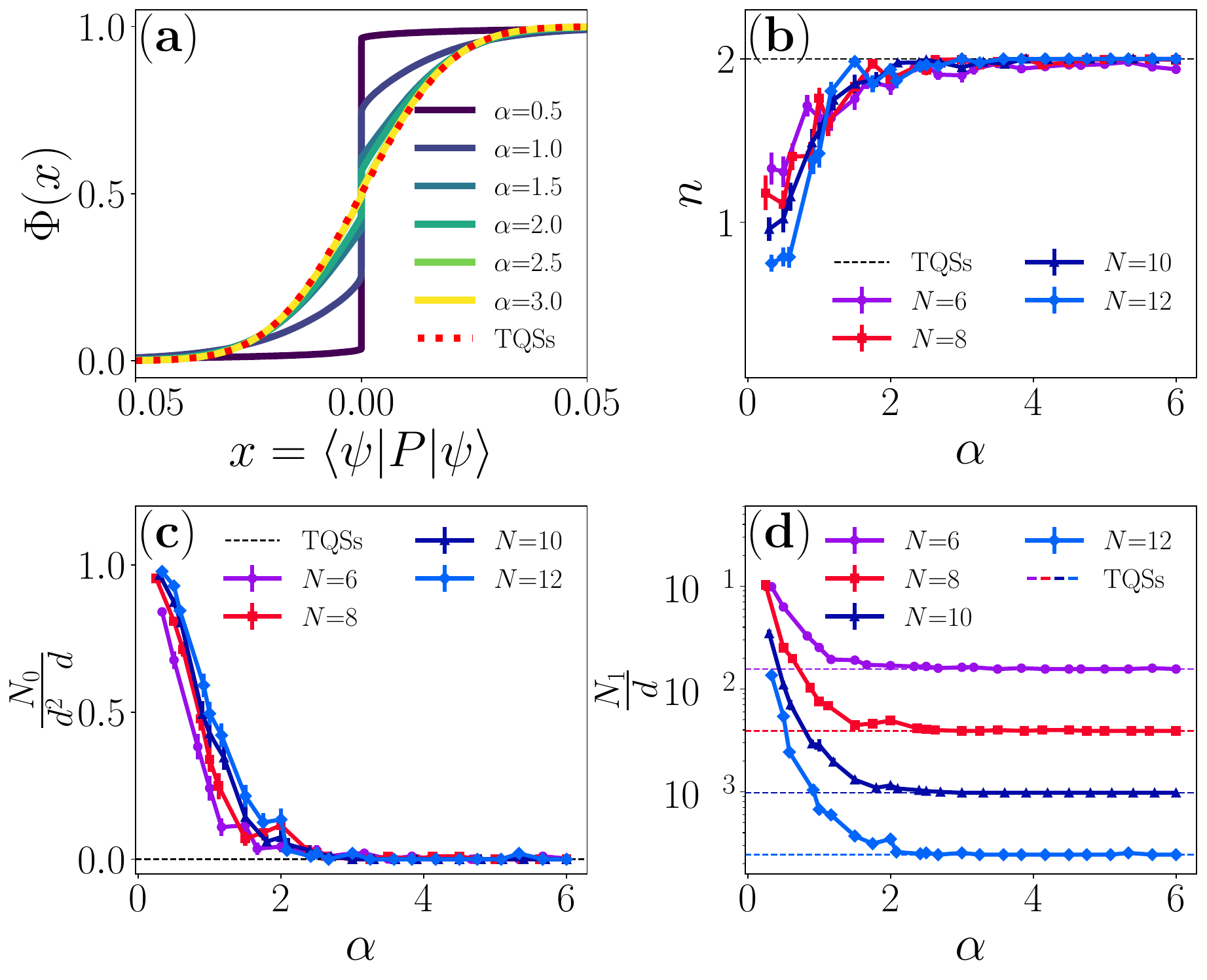}
\caption{Analysis of the Pauli spectrum in rand-QAOA at depth $p=10^2$. (a) Average distributions of the Pauli spectrum for multiple clause densities at fixed system size $N=12$. (b)--(d) Variational parameters $n$, $N_0$, and $N_1$, respectively, as functions of the clause density for several system sizes. We fit the model to each problem instance in the dataset and show the average behavior, with error bars corresponding to the standard error of the mean. In the limit $\alpha \gg \alpha_c$ and large circuit depth, the Pauli-spectrum distribution of rand-QAOA states approaches that of TQSs.}
\label{Fig:fit_cdf_random_qaoa}
\end{figure}

Having characterized the scaling of magic in QAOA, we now extend our study by examining the Pauli spectrum. The Pauli spectrum can provide a more complete picture of the magic profile \cite{Turkeshi_Pauli_Spectrum_2025}, much as the entanglement spectrum reveals non-trivial information about key features of correlated systems \cite{LAFLORENCIE_2016_ENT_REVIEW}. We first examine how the distribution changes for several representative clause densities, and then introduce a phenomenological variational model to characterize the distribution across system sizes and clause densities.

In our study, we analyze the statistics using the probability density function (PDF) $\Pi(x)$ and the cumulative distribution function (CDF) $\Phi(x)$ of the variable 
\begin{equation}
    x = \langle \psi_p(\vec{\boldsymbol{\beta}}_p, \vec{\boldsymbol{\gamma}}_p) | P | \psi_p(\vec{\boldsymbol{\beta}}_p, \vec{\boldsymbol{\gamma}}_p) \rangle,
    \qquad P \in \mathcal{P}_N,
    \label{eq:spectrum-var}
\end{equation}
for the QAOA states $\ket{{\psi_p(\vec{\boldsymbol{\beta}}_p, \vec{\boldsymbol{\gamma}}_p)}}$ defined in Eq.~\eqref{Eq:VariationalStatevector}.

\subsubsection{\textup{rand-QAOA}}
\label{Section:results_spectrum_random_qaoa}

We begin by examining how the Pauli-spectrum distribution varies with problem hardness in large-depth rand-QAOA circuits. Fig.~\ref{Fig:fit_cdf_random_qaoa}(a) shows the average CDF at $p = 10^2$ for a fixed system size $N = 12$ and several clause densities.
At low clause densities, the CDF exhibits a sharp transition near $x = 0$, indicating that a large fraction of Pauli expectation values are concentrated in this region. As $\alpha$ increases, the CDF broadens and approaches the Haar benchmark for $\alpha \gg \alpha_c$. This behavior is consistent with the convergence of the magic scaling shown in Fig.~\ref{Fig:magic_scaling_random_qaoa}. We note that, as $N \rightarrow \infty$, the distribution of Haar-random states converges to that of TQSs [see Eq.~\eqref{Eq:CDF_TQSs}] \cite{Turkeshi_Pauli_Spectrum_2025}. We therefore use the TQSs notation throughout this section, as the exponential decay of TQSs in Eq.~\eqref{Eq:PDF_TQSs} facilitates the analytical calculations using our variational model shown below.
 Overall, this analysis provides a complementary perspective on the result in Sec.~\ref{Section:magic_scaling_numerics_random_results}: at large clause densities, large-depth rand-QAOA circuits generate states whose statistical properties approach those of TQSs.

After identifying an analytical benchmark that agrees with the numerical simulations in the large-clause-density regime, we now extend our analysis to arbitrary problem hardness. At $\alpha=0$, the Pauli spectrum is analytically solvable, since it corresponds to that of the equal superposition state. As shown in Appendix~\ref{Section:appendix_variational_model}, the PDF contains delta functions at $x=0$ and $x=1$. For $\alpha \gg \alpha_c$, the TQSs benchmark instead exhibits an exponential decay alongside a delta function at $x=1$. Motivated by the $\alpha=0$ and $\alpha \gg \alpha_c$ limits, we propose the following phenomenological variational model to capture the statistics of the Pauli spectrum at arbitrary $\alpha$ (see Appendix \ref{Section:appendix_variational_model} for details):
\begin{equation}
    \Pi^{\mathrm{var}}(x) = \frac{N_0}{d^2}\delta(x) + \frac{N_1}{d^2}\delta(x-1) + \frac{d^2-N_1-N_0}{d^2}G_{b,n}(x),
    \label{Eq:PDF_model}
\end{equation}
where 
\begin{equation}
    G_{b,n}(x) = \frac{n b^{1/n}}{2\gamma\left(\frac{1}{n},b\right)}e^{-b|x|^n}
\end{equation}
captures the exponential decay of TQSs. Here, $n, N_0, N_1$ are variational parameters and $b$ is a function of these parameters determined by the purity constraint of the QAOA states. In addition, $\gamma(s,x)=\int_0^x t^{s-1}e^{-t}\,dt$ denotes the lower incomplete gamma function. 

The variational parameters as functions of clause density are shown in Fig.~\ref{Fig:fit_cdf_random_qaoa}(b)--(d). We do not fit the PDF directly to the data; details of the fitting protocol are provided in Appendix~\ref{Section:fitting_analysis_appendix}. The fitted parameter $n$, shown in Fig.~\ref{Fig:fit_cdf_random_qaoa}(b), typically increases with clause density and saturates at $n=2$, corresponding to the exponential decay form of TQSs in Eq.~\eqref{Eq:PDF_TQSs}.  In addition, $N_0$ and $N_1$, shown in Fig.~\ref{Fig:fit_cdf_random_qaoa}(c) and Fig.~\ref{Fig:fit_cdf_random_qaoa}(d) respectively, decrease with clause density, and saturate to values consistent with the TQSs benchmark. Thus, the model recovers the TQSs benchmark up to small corrections; see Appendix~\ref{Section:appendix_variational_model}. Finally, as shown in Appendix~\ref{Section:fitting_analysis_appendix}, the mean squared error (MSE) between the variational and numerically obtained CDFs remains small, and the magic scaling is accurately recovered across the range of clause densities considered, supporting the model’s validity.

\subsubsection{\textup{opt-QAOA}}
\label{Section:Pauli_spectrum_results}
\begin{figure}[t!]
\centering
\includegraphics[width=0.5\textwidth,keepaspectratio]{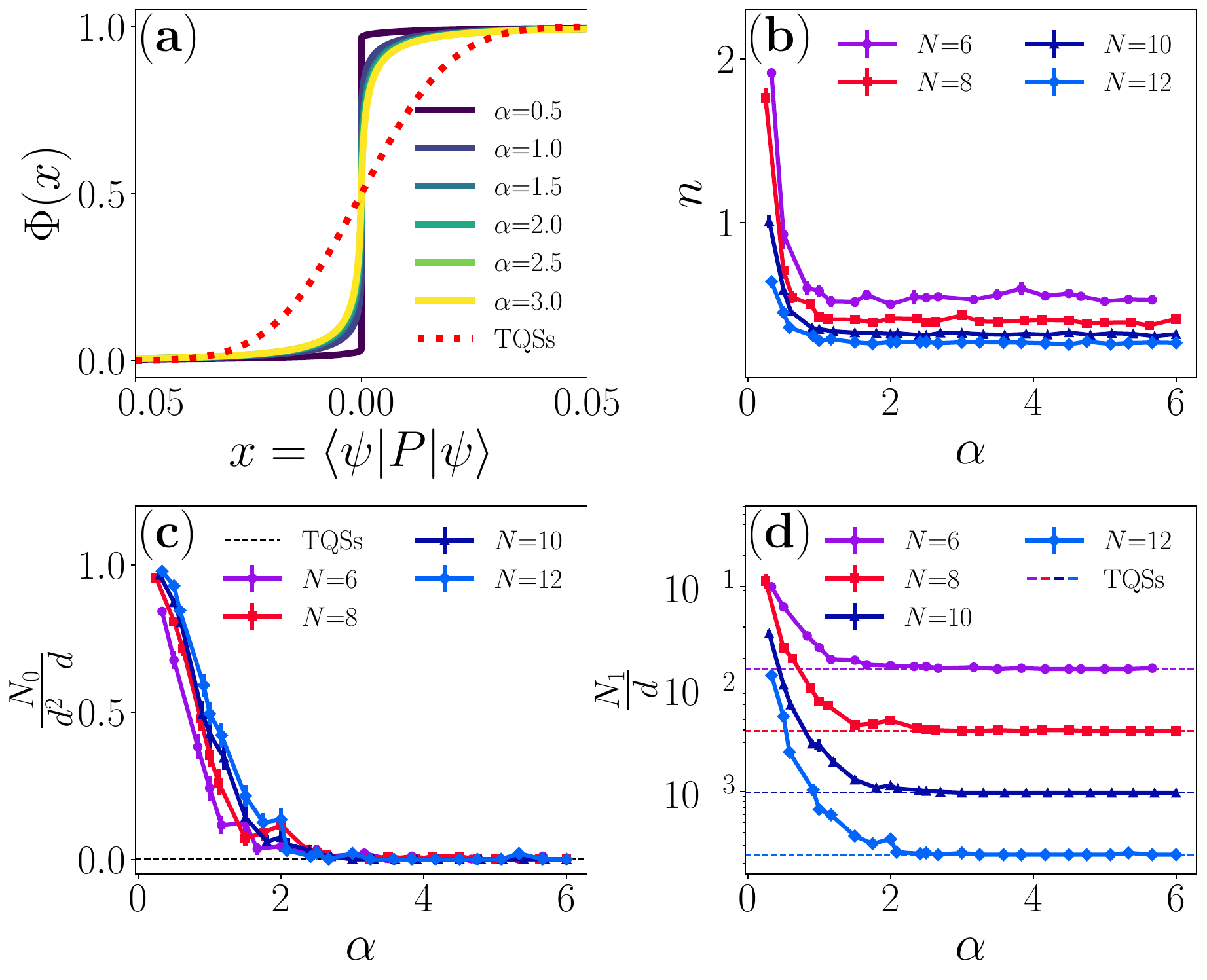}
\caption{Analysis of the Pauli spectrum in opt-QAOA at depth $p=p_c$ with approximation ratio $r \geq 0.99$. The analysis is performed at layer $\ell \leq p_c$ with maximum SRE. (a) Average distributions of the Pauli spectrum for multiple clause densities at fixed system size $N=12$. (b)--(d) Variational parameters $n$, $N_0$, and $N_1$, respectively, as functions of the clause density for several system sizes. We fit the model to each problem instance in the dataset and show the average behavior, with error bars corresponding to the standard error of the mean. The parameter $n$ depends on the problem hardness in a way that differs from the rand-QAOA case shown in Fig.~\ref{Fig:fit_cdf_random_qaoa}(b).}
\label{Fig:fit_cdf_optimized_qaoa}
\end{figure}

Following the methodology described in Sec.~\ref{Section:magic_scaling_numerics_optimized_results}, we consider the minimum QAOA depth $p=p_c$ at which the average approximation ratio reaches $r\geq 0.99$. We then characterize the Pauli-spectrum distribution at the layer $\ell\leq p_c$ that maximizes the average magic. For each system size and clause density $(N,\alpha)$, we restrict the analysis to cases where the convergence criterion is satisfied, omitting all others from the figures in this section.

We begin by examining the CDF at fixed system size $N=12$, shown in Fig.~\ref{Fig:fit_cdf_optimized_qaoa}(a). Similar to the rand-QAOA case, a distribution with a steep change near $x=0$ is observed for low clause densities. As the problem hardness increases, the CDF broadens but remains more localized around $x=0$ than that of TQSs. This behavior is consistent with the analysis in Sec.~\ref{Section:magic_scaling_numerics_optimized_results}, which showed that TQSs exhibit greater magic than opt-QAOA states.

We next consider arbitrary system sizes and problem hardness and compare the analysis with that for rand-QAOA discussed in Sec.~\ref{Section:results_spectrum_random_qaoa}. We apply the variational model and present the results in panels (b)--(d) of Fig.~\ref{Fig:fit_cdf_optimized_qaoa}. The parameters $N_0$ and $N_1$, shown in panels (c) and (d), closely match the trends observed for rand-QAOA in the corresponding panels of Fig.~\ref{Fig:fit_cdf_random_qaoa}. However, the parameter $n$ in Fig.~\ref{Fig:fit_cdf_optimized_qaoa}(b) initially decreases before converging to a system size-dependent value. In contrast, for rand-QAOA, $n$ converges to a system size-independent value [see Fig.~\ref{Fig:fit_cdf_random_qaoa}(b)]. Further analysis is needed to determine whether the observed similarities in $N_0$ and $N_1$ and differences in $n$ relative to the rand-QAOA result from the QAOA training protocol and fitting procedure or reflect an intrinsic feature of the MAX 2-SAT problem. Nevertheless, our analysis provides an approach for quantifying the Pauli-spectrum distribution in opt-QAOA circuits.

\section{Conclusions}
\label{Section:Discussion}
We investigate the interplay between the classical hardness of computational problems and nonstabilizerness, also known as magic, in QAOA. Specifically, we perform noiseless simulations of rand-QAOA and opt-QAOA to study the SRE as a function of the classical hardness of the MAX SAT problem.

This work has three main outcomes. First, we find that the dynamics of magic differ between rand-QAOA and opt-QAOA. In the former case, magic typically increases with QAOA depth until it saturates at a value that depends on both the clause density and the system size. In the latter case, $p$-QAOA exhibits a peak in magic, whose location shifts with clause density and, for harder problems, converges to $\ell \approx p/2$. Although such a mid-circuit peak was recently identified in QAOA using the Sherrington--Kirkpatrick model \cite{Capecci_magic_QAOA_2025}, we go beyond that analysis to show that this behavior is directly related to the features of the computational problem. Second, we examine the scaling of the maximum magic with respect to system size and clause density. We present numerical evidence that magic follows a volume-law scaling with a slope that depends on the clause density, and that, under the appropriate normalization, the magic scaling for different system sizes collapses onto a single function of the clause density. Finally, we introduce a phenomenological variational model to examine the statistics of the Pauli spectrum, defined as the set of expectation values of all Pauli operators. Our variational model captures key features of this distribution across a wide range of clause densities, providing a quantitative framework for exploiting the statistics of the Pauli spectrum in QAOA. Overall, our analysis establishes a direct connection between the classical hardness of the MAX SAT problem and the quantum resources required to solve it.

Our work opens several directions for future research. One research line could be to study magic in other QAOA ans\"atze. While we focused on the canonical QAOA ansatz, a variety of variants have been proposed in recent years (see Ref.~\cite{Blekos2024Review} for a review), and their distinct features may lead to qualitatively different magic profiles. In addition, future work could aim to characterize the interplay between magic and algorithmic training convergence, and whether this relationship can be exploited to accelerate training convergence~\cite{Capecci_magic_QAOA_2025}. Beyond better algorithms, this will further clarify the role of magic in quantum optimization, as previous work has shown that high-quality solutions can be obtained even with low or vanishing magic \cite{Ravi_CAFQA_2023, Bharadwaj_SPIQ_2026}. Finally, while this work focused on the MAX SAT problem, the same analysis could be extended to other problem classes to identify those that can be solved at scale with minimal quantum resources on near-term devices.

\acknowledgements
This work was supported in part by the U.S. Department of Energy, Office of Science, Office of Advanced Scientific Computing Research under Award Number DE-SC0024163. G.A. also acknowledges additional support from AHEPA’s Constantine and Patricia Mavroyannis Scholarship.

\appendix
\begin{figure}[t!]
\centering
\includegraphics[width=0.5\textwidth,keepaspectratio]{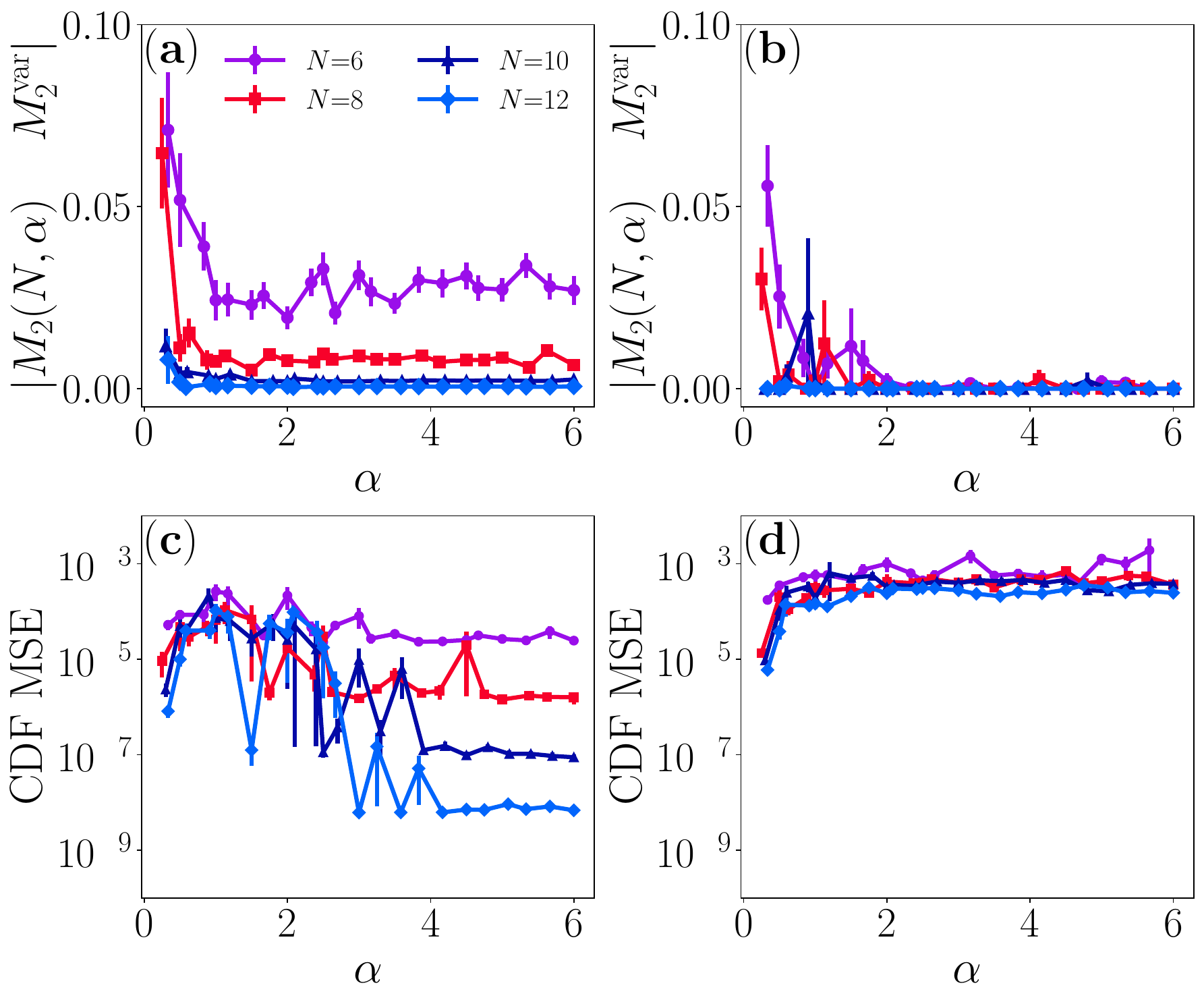}
\caption{Performance of the proposed variational model. We fit the model to each problem instance in the dataset and show the average behavior, with error bars corresponding to the standard error of the mean. (a,b) Comparison of the magic predicted by the model with the magic obtained from numerical simulations for rand-QAOA and opt-QAOA, respectively. (c,d) The MSE between the CDF predicted by the model and the numerically obtained CDF. The results show that the variational model captures key features of the Pauli-spectrum distributions.}
\label{Fig:model_performance}
\end{figure}

\section{Variational model for Pauli spectrum distribution}
\label{Section:appendix_variational_model}

\begin{figure*}[t!]
\centering
\includegraphics[width=\textwidth, height=0.20\textheight, keepaspectratio
]{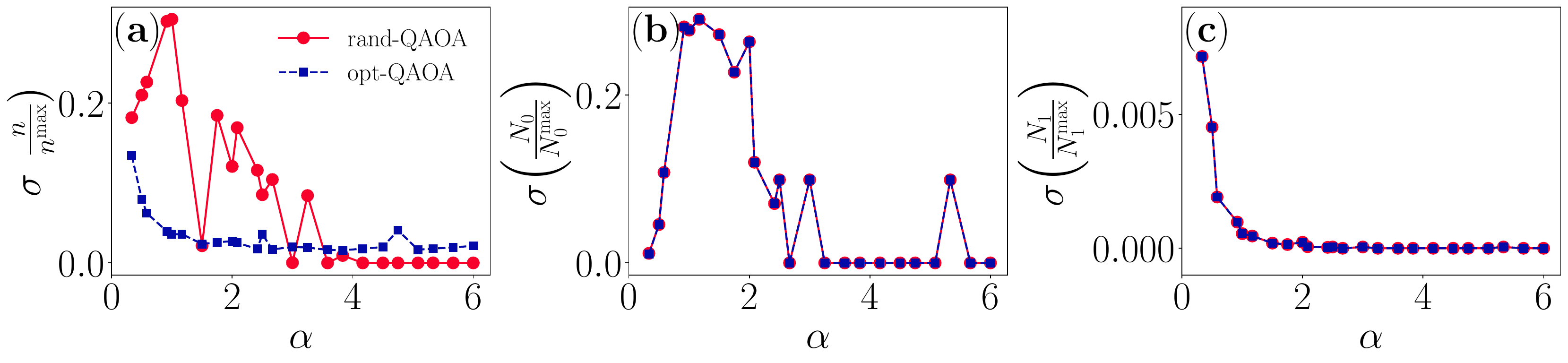}
\caption{Statistics of the proposed variational model for $N=12$. We apply the model to each problem instance and examine the standard deviations of the resulting parameters. The parameters $n$, $N_0$, and $N_1$, shown in panels (a), (b), and (c), respectively, are normalized by their maximum values, as described in the appendix. The parameters are more concentrated in the high-clause-density regime.}
\label{Fig:statistics_appendix}
\end{figure*}

Here, we introduce the variational model used in the analysis of Sec.~\ref{Section:results_spectrum} of the main text. Specifically, we construct a variational PDF and CDF to characterize the statistics of Eq.~\eqref{eq:spectrum-var}. We first examine the two limiting regimes. At $\alpha=0$, the $N-$qubit QAOA state reduces to the equal superposition over all computational basis states, for which the PDF takes the form
\begin{equation}
    \Pi^{\alpha=0}(x) = \frac{d^2-d}{d^2}\delta(x)+ \frac{d}{d^2}\delta(x-1),
    \label{Eq:PDF_alpha_zero}
\end{equation}
where $d=2^N$. In contrast, at large clause densities, the results presented in Sec.~\ref{Section:magic_scaling_numerics_random_results} show that the magic of rand-QAOA states converges to that of Haar states, which also approaches that of TQSs in the limit $N \rightarrow \infty$. Therefore, the PDF in that limit approaches \cite{Turkeshi_Pauli_Spectrum_2025}
\begin{equation}
\Pi^{\mathrm{TQSs}}(x)
=
\left(1-\frac{1}{d^2}\right)
\frac{\exp\left[-\frac{x^2}{2b_{\mathrm{TQSs}}}\right]}
{\sqrt{2\pi b_{\mathrm{TQSs}}}}
+
\frac{\delta(x-1)}{d^2},
\label{Eq:PDF_TQSs}
\end{equation}
where $b_{\mathrm{TQSs}}=(d+1)^{-1}$. The corresponding CDF is obtained from $\Phi^{\mathrm{TQSs}}(x)= \int_{-\infty}^{x}\Pi^{\mathrm{TQSs}}(t) \, dt$:

\begin{equation}
    \Phi^{\mathrm{TQSs}}(x) = \frac{1}{2}\left(1-\frac{1}{d^2}\right) \left[1 + \mathrm{erf}(\frac{x}{\sqrt{2b_{\mathrm{TQSs}}}}) 
    \right] + \frac{\Theta(x-1)}{d^2}.
    \label{Eq:CDF_TQSs}
\end{equation}
We note that Eq.~\eqref{Eq:PDF_TQSs} in Ref.~\cite{Turkeshi_Pauli_Spectrum_2025}, and consequently our derivation of Eq.~\eqref{Eq:CDF_TQSs}, is normalized over $\mathbb{R}$ rather than over the Pauli spectrum's allowed support, $x \in [-1,1]$. Nevertheless, it remains a good approximation since the corrections rapidly vanish with increasing system size. Together, Eq.~\eqref{Eq:PDF_alpha_zero} and Eq.~\eqref{Eq:PDF_TQSs} provide reference points for the PDF in the easy- and hard-problem limits, respectively.

We introduce a variational model that interpolates between the two limiting forms across a wide range of clause densities. Specifically, we propose the variational PDF of Eq.~\eqref{Eq:PDF_model}, which contains three independent variational parameters $n$, $N_0$ and $N_1$, while $b$ is determined from these parameters and $d$, as shown in Appendix \ref{Section:fitting_analysis_appendix}. The terms  $\delta(x)$ and $\delta(x-1)$, together with the exponential functional dependence, capture the characteristic features of the distributions in Eq.~\eqref{Eq:PDF_alpha_zero} and Eq.~\eqref{Eq:PDF_TQSs}, with each contribution controlled by different variational parameters.  

Although the variational model is motivated by the PDF's limiting behavior, we evaluate its performance using the CDF, which we find is numerically more stable near $x=0$. This is particularly relevant at low clause densities, where the Pauli spectrum is concentrated around $x=0$, as shown in Fig.~\ref{Fig:fit_cdf_random_qaoa}(a) and Fig.~\ref{Fig:fit_cdf_optimized_qaoa}(a). The CDF follows from the PDF as
\begin{equation*}
    \Phi^{\mathrm{var}}(x)=\int_{-1}^{x}\Pi^{\mathrm{var}}(t)\,dt.
\end{equation*}
Performing the integration yields

\begin{equation}
\begin{aligned}
    \Phi^{\mathrm{var}}(x)
    ={}& \frac{N_0}{d^2}\Theta(x)
    + \frac{N_1}{d^2}\Theta(x-1) \\
    &+ \frac{1}{2}\left(1-\frac{N_0+N_1}{d^2}\right)
    \left[
        1+\operatorname{sgn}(x)
        \frac{\gamma\left(\frac{1}{n},b|x|^n\right)}
        {\gamma\left(\frac{1}{n},b\right)}
    \right],
\end{aligned}
\label{Eq:CDF_model}
\end{equation}
where $\operatorname{sgn}(x)$ and $\Theta(x)$ denote the sign and Heaviside step functions, respectively. Finally, the magic predicted by the variational model is given by Eq.~\eqref{Eq:SRE_given_a} with
\begin{equation}
M^{\mathrm{var}}_2 = -\ln \left( \frac{N_1}{d}
 + \frac{d^2-N_0-N_1}{d}\,b^{-4/n}
   \frac{\gamma\left(\frac{5}{n},b\right)}
        {\gamma\left(\frac{1}{n},b\right)} \right),
\label{Eq:magic_model}
\end{equation}
where we used $M^{\mathrm{var}}_2 = -\ln \left( d \langle x^4\rangle \right)$ to derive the expression \cite{Turkeshi_Pauli_Spectrum_2025}. In the next section, we describe how we fit the variational model to the numerical simulations.

\section{Fitting analysis}
\label{Section:fitting_analysis_appendix}

Having introduced the variational model in Appendix~\ref{Section:appendix_variational_model}, we next describe the fitting protocol used to characterize the statistics of the QAOA Pauli spectrum of a given problem instance. We extract the parameters $N_0$ and $N_1$ directly from the simulated Pauli spectrum, without further optimization. For the initial guess of $n$, we perform a grid search and select $n$ that minimizes the loss function, namely the absolute difference between the predicted magic and the magic obtained from numerical simulations. The parameters $N_0$ and $N_1$ are held fixed at their values from the simulated Pauli spectrum throughout the grid search for $n$. We then perform a bounded optimization over $n$ in the interval $n \in [0,2]$, with bounds determined by the benchmarks in Eqs.~\eqref{Eq:PDF_alpha_zero} and \eqref{Eq:PDF_TQSs}. Finally, $b$ is not an independent variational parameter, as it is determined by the parameters $n$, $N_0$, $N_1$, and $d$ through the purity constraint $d\langle x^2 \rangle = 1$ for QAOA states. Imposing that constraint gives
\begin{equation*}
    b^{-2/n}
    \frac{
    \gamma\left(\frac{3}{n},b\right)
    }{
    \gamma\left(\frac{1}{n},b\right)
    }
    =
    \frac{d-N_1}
    {d^2-N_0-N_1}.
\end{equation*}
The resulting fits are shown for multiple system sizes and clause densities in Fig.~\ref{Fig:model_performance}. In panels (a) and (b), we compare the magic obtained from rand-QAOA and opt-QAOA, respectively, with that predicted by the fitted variational model. In both cases, the absolute discrepancy is less than 0.1, indicating good overall agreement. As an additional diagnostic tool, we also evaluate the MSE between the numerically obtained CDF and that of the variational model in Eq.~\eqref{Eq:CDF_model}. As shown in panels (c) and (d), the MSE remains small, indicating that the model accurately describes the CDFs for both rand-QAOA and opt-QAOA. This analysis shows that our variational model can characterize the Pauli spectrum in QAOA with good accuracy.

Finally, we examine the statistics of the variational parameters. Fig.~\ref{Fig:statistics_appendix} shows the standard deviations of the resulting parameters across problems for $N=12$. For visual clarity, we normalize $n$, $N_0$, and $N_1$ by their respective maximum values, $n^{\max}=2$, $N_0^{\max}=d^2-d$, and $N_1^{\max}=d$, as given by the benchmarks in Eqs.~\eqref{Eq:PDF_alpha_zero} and~\eqref{Eq:PDF_TQSs}. Across all cases, the standard deviations are generally larger at lower clause densities and tend to decrease as the problem hardness increases. In addition, we observe a similar behavior between rand-QAOA and opt-QAOA for the standard deviation of $N_0$ and $N_1$ in Fig.~\ref{Fig:statistics_appendix}(b) and Fig.~\ref{Fig:statistics_appendix}(c), respectively. These results are consistent with the analysis presented in Figs.~\ref{Fig:fit_cdf_random_qaoa} and~\ref{Fig:fit_cdf_optimized_qaoa}. Overall, we observe reduced variability in the variational parameters across problem instances in the high-clause-density regime, indicating that their statistics are more concentrated.

\end{document}